\documentclass[lettersize,journal]{IEEEtran}
\usepackage{amsmath,amsfonts}
\usepackage{algorithmic}
\usepackage{algorithm}
\usepackage{array}
\usepackage[caption=false,font=normalsize,labelfont=sf,textfont=sf,labelformat=simple]{subfig}
\usepackage{textcomp}
\usepackage{stfloats}
\usepackage{url}
\usepackage{verbatim}
\usepackage{graphicx}
\usepackage{cite}
\usepackage{xcolor}
\newcommand{\rev}[1]{\textcolor{black}{#1}}

\begin{document}

\title{Waveforms as an Operating System:\\A Signal-Channel Abstraction for AI-RAN}



\author{Hanju~Yoo,~\IEEEmembership{Member,~IEEE,}
Minjae Ko,~\IEEEmembership{Graduate Student Member,~IEEE,}
Songkuk~Kim,~\IEEEmembership{Member,~IEEE,}~Chan-Byoung~Chae,~\IEEEmembership{Fellow,~IEEE}, and~Robert W. Heath, Jr.,~\IEEEmembership{Fellow,~IEEE}
\thanks{H. Yoo, M. Ko, S. Kim, and C.-B. Chae are with the School of Integrated Technology, Yonsei University, Seoul 03722, South Korea (e-mail: \{hanju.yoo, cloner99, songkuk, cbchae\}@yonsei.ac.kr).}
\thanks{R. W. Heath, Jr. is with the Department of Electrical and Computer Engineering, University of California San Diego, La Jolla, CA, 92093 USA (e-mail: rwheathjr@ucsd.edu)}%
\thanks{This work was in part supported by the Institute of Information \& Communications Technology Planning \& Evaluation (IITP) grant funded by the Korean government (MSIT) (Nos. RS-2024-00428780 and RS-2024-00453301).}
\thanks{Manuscript received March XX, 2026; revised September XX, 2026.}}

\markboth{IEEE Wireless Communications}%
{Shell \MakeLowercase{\textit{et al.}}: IEEE Wireless Communications}

\IEEEpubid{0000-0000/00\$00.00~\copyright~2026 IEEE}

\maketitle

\begin{abstract}
Artificial intelligence-radio access network (AI-RAN) systems operating directly on in-phase/quadrature (I/Q) symbols are typically trained under fixed statistical assumptions, most notably under additive white Gaussian noise (AWGN). In practical deployments, however, wireless channels and radio frequency (RF) hardware exhibit diverse, environment-dependent distortion statistics that cannot be captured by a single training distribution. AI-generated symbols are also model-dependent and opaque, introducing uncertainty in RF front-end design. This article argues that AI-RAN requires an abstraction layer, analogous to an operating system in computing, that mediates between black-box AI models and heterogeneous wireless channels. We propose a waveform-level abstraction framework that regularizes both signal and error statistics at the AI-RF interface. \rev{Specifically, we identify distinct waveform-design requirements for AI-native systems and develop corresponding principles for regularizing model-dependent signal statistics and deployment-dependent errors.} This framework suggests a path toward train-once, deploy-broadly operation through a standardized statistical interface, supported by over-the-air experiments, and positions waveform design as an architectural tool for robust, portable, and scalable AI-native wireless systems.


\end{abstract}


\section{Introduction}

\begin{figure*}[t]
  \centering
  \includegraphics[width=0.99\textwidth]{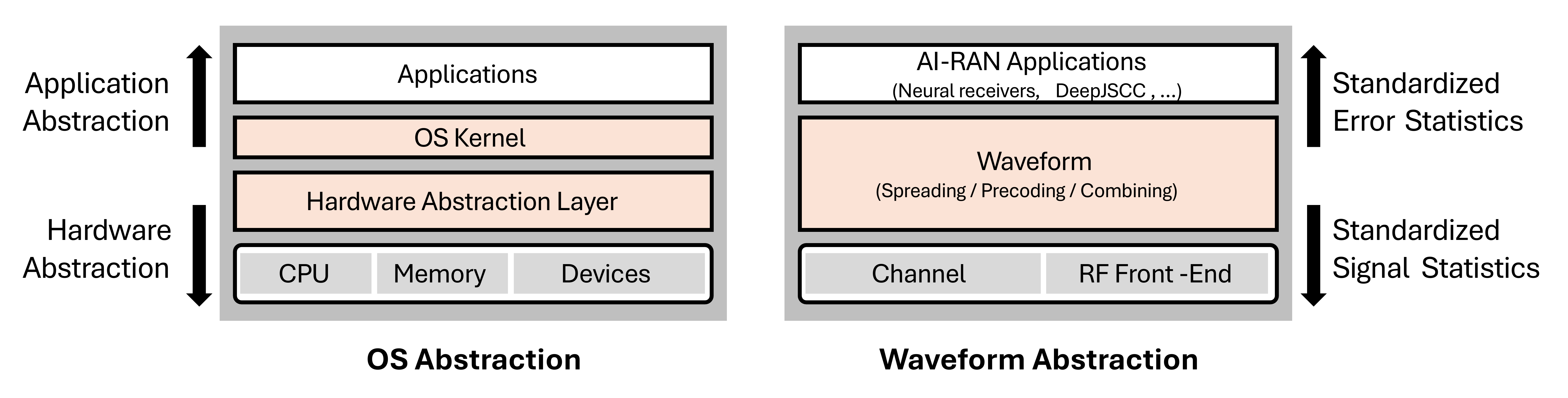}
    \caption{Architectural analogy between operating-system abstraction and waveform abstraction in AI-RAN. Waveform processing regularizes model-facing error statistics and RF-facing signal statistics, providing a stable interface between AI-native applications and heterogeneous channels and RF hardware.
}   
  \label{fig:abstraction}
\end{figure*}

\IEEEPARstart{T}{he} integration of artificial intelligence (AI) into the radio access network (RAN), often referred to as AI-RAN or an AI-native air interface, is reshaping wireless system design. A growing body of work adopts data-driven air interface approaches that operate directly in the physical signal domain, particularly on in-phase and quadrature (I/Q) symbols. Representative examples include deep joint source-channel coding (DeepJSCC) for semantic communications~\cite{BeyondBits,bourtsoulatze2019deep,wang2023improved,yoo2025bridging}, neural receivers that replace conventional estimation and detection blocks~\cite{zhao2021deep}, and autoencoder-based channel state information (CSI) feedback methods~\cite{jialong2023deep}. In these architectures, neural networks generate or process continuous complex-valued symbols, effectively learning physical-layer signal mappings. Recent work has also explored end-to-end learned physical-layer mappings and waveform co-design~\cite{ait2022waveform}. More recent studies have considered OFDM-compatible DeepJSCC prototyping and semantic-aware waveform constructions tailored to particular semantic pipelines or latent symbol representations~\cite{chi2025deepstream}.

The ultimate objective of such systems is robust operation in diverse real-world environments. This goal is, however, challenged by the large variability of the physical layer (PHY). Wireless channels exhibit environment- and site-specific characteristics such as frequency selectivity and time-varying fading, while radio frequency (RF) hardware introduces non-ideal distortions including power amplifier nonlinearity and phase noise~\cite{corvaja2010sinr,yoo2025bridging}. Training a dedicated AI model for every combination of channel and hardware condition is prohibitively costly and operationally inflexible, severely limiting portability. Conversely, attempting to train a single general-purpose model to span all possible variations may exceed the model’s capacity, leading to degraded performance.\IEEEpubidadjcol

To address this trade-off, many existing works rely on simplified reference channel models, most notably the additive white Gaussian noise (AWGN) channel~\cite{bourtsoulatze2019deep,wang2023improved,yoo2025bridging}. In this paradigm, the AI model is trained to combat simple Gaussian noise, while channel fading and phase rotations are handled separately through conventional pilot-based equalization. This paradigm, however, reveals clear limitations upon deployment. Even after equalization, the effective impairment observed by the AI model rarely matches the white Gaussian distribution assumed during training. Residual channel estimation errors, colored hardware noise, carrier frequency offset, and nonlinear distortions result in structured and sometimes heavy-tailed error statistics, causing significant performance degradation under mismatch, as shown in our prior work~\cite{yoo2025bridging} and in~\cite{yoo2026train}. Alternative strategies include robust training and online adaptation across deployments~\cite{zhang2025o2sc}. These approaches primarily modify the AI model or its training procedure to tolerate mismatch. \rev{The direction pursued here is different: rather than optimizing the model for each operating condition, it seeks to address deployment variability outside the learned model, leaving both the model and the physical channel unchanged.}

The arbitrary nature of AI-generated signals compounds this challenge, creating a \emph{double black-box} problem. Not only must the AI model contend with unpredictable physical channels, but the RF front-end must also process signals whose statistical properties depend on the specific neural architecture, loss function, and task. Unlike conventional modulation schemes such as quadrature amplitude modulation (QAM), which have well-defined geometric and statistical characteristics, AI-generated symbol constellations are opaque and highly variable. 
\rev{This model dependence creates a waveform-design condition that differs from conventional communications: the input-symbol statistics are no longer fixed a priori by a prescribed constellation, but can vary with the AI model, task, and training procedure. Our prior work~\cite{yoo2025symbol} develops a statistical model for AI-generated semantic symbol distributions and shows that their tail behavior can vary substantially across models. Waveform design must therefore remain robust to the statistics of its input, rather than being optimized under a single predefined symbol distribution.}
\rev{From an RF perspective, this opacity complicates power amplifier (PA) operation because AI-generated signals may exhibit model-dependent tail behavior and sporadic high-amplitude excursions, making peak statistics and the required back-off difficult to predict. Conservative back-off reduces power efficiency, whereas insufficient back-off can introduce clipping and nonlinear distortion~\cite{shao2022semantic,yoo2025symbol}.}

To address this issue, we argue that AI-RAN requires an explicit \emph{abstraction layer} between the logical AI model and the physical medium, analogous to the role of an operating system (OS) in computing. Fig.~\ref{fig:abstraction} illustrates the OS analogy and the proposed waveform abstraction viewpoint. In this view, waveform design can serve as a statistical abstraction layer between AI models and RF hardware by regularizing both signal and error statistics into a more standardized interface. This abstraction can reduce the exposure of the AI model to channel and hardware variability, while shaping AI-generated signals into forms more compatible with RF constraints. By shifting the design focus from learning specific channel conditions to managing the AI-RF interface, this perspective suggests a path toward a practical \emph{train-once, deploy-broadly} paradigm.

\rev{
Building on this abstraction perspective, this article develops two-sided waveform-design requirements spanning model-dependent signal statistics and deployment-dependent error statistics. On the signal side, we examine how waveform-induced statistical mixing reshapes time-domain signal statistics and affects PAPR under different input tail behaviors, while on the decoder side we consider the regularization of deployment-dependent errors. As an illustrative realization, we use the spreading-based waveform developed in our concurrent work~\cite{yoo2026train}. Extending that work, which primarily examines decoder-side training-deployment mismatch in semantic image communication and provides detailed mathematical and component-wise analyses of the waveform, this article broadens the scope to both signal- and error-side regularization and formulates waveform processing as a statistical abstraction layer between AI models and the physical layer. We further validate this perspective across multiple AI-RAN tasks and diverse over-the-air (OTA) environments.
}

\section{From Generalization Gap to Statistical Abstraction in AI-RAN}

In this section, we motivate why the AI-RF boundary itself must be rethought as an interface problem. The generalization gap of AI-RAN systems arises from a mismatch between training assumptions and deployment realities. From the physical-layer perspective, wireless channels and RF hardware introduce environment-dependent variability that is difficult to model exhaustively. Practical impairments such as frequency-selective fading, mobility-induced Doppler shifts, carrier frequency offset (CFO), and imperfect channel estimation produce distortion statistics that are correlated across time and frequency~\cite{corvaja2010sinr,yoo2025bridging}. These statistics often deviate from the independent Gaussian noise assumed during training. Even after conventional equalization, the residual impairments can remain structured and sometimes heavy-tailed, i.e., more likely than a Gaussian to produce extreme errors~\cite{yoo2026train,corvaja2010sinr}. 

\begin{figure*}[!t]
\centering
\subfloat[]{%
\includegraphics[width=0.32\textwidth]{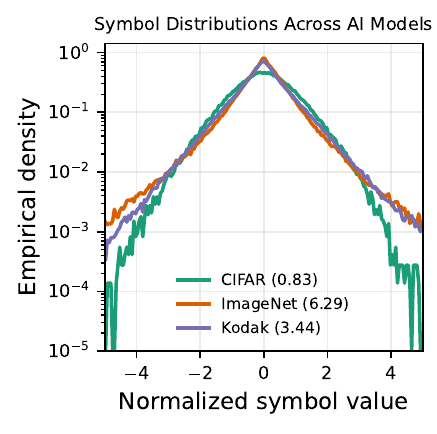}
\label{fig:symbol_distributions}
}
\hfill
\subfloat[]{%
\includegraphics[width=0.32\textwidth]{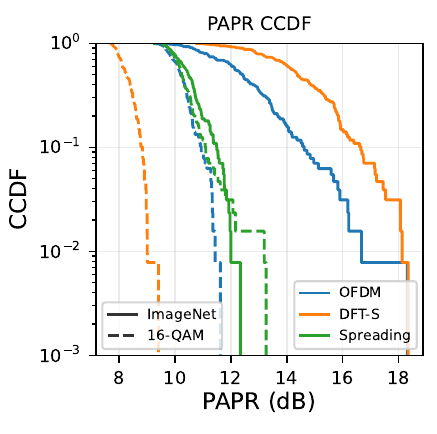}
\label{fig:papr_ccdf}
}
\hfill
\subfloat[]{%
\includegraphics[width=0.32\textwidth]{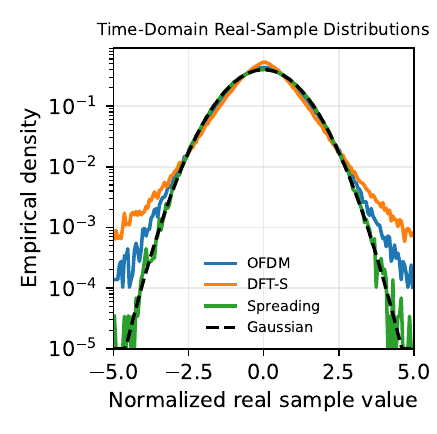}
\label{fig:waveform_distributions}
}
\caption{\rev{Source- and waveform-dependent signal statistics motivating waveform abstraction. (a) Empirical log-density of normalized semantic symbols for CIFAR, ImageNet, and Kodak inputs; parentheses report excess kurtosis (zero for a Gaussian). (b) PAPR CCDFs of ImageNet semantic symbols and 16-QAM under OFDM, DFT-S-OFDM, and spreading. (c) Empirical log-density of normalized real-valued time-domain samples under different waveform mappings, with a unit-variance Gaussian reference.}}
\end{figure*}

At the same time, AI-generated signals introduce an additional and often overlooked source of variability. Unlike conventional modulation schemes such as QAM, whose geometric and statistical properties are fixed by design, symbols produced by AI models are inherently model-dependent. Their marginal distributions, higher-order moments, and correlation structures vary with the network architecture, training objective, and task~\cite{yoo2025symbol}. As shown conceptually in Fig.~\ref{fig:symbol_distributions}, different AI models can generate symbols with vastly different excess kurtosis and tail behavior, even when operating at the same average power; all three symbol distributions were obtained from pretrained models reported in our prior work~\cite{yoo2025symbol}. For example, the ImageNet-trained model exhibits the heaviest tails among the three, which makes direct symbol-preserving mappings more vulnerable to \rev{rare high-amplitude peaks}. This symbol-side variability further \rev{complicates robust deployment}, as RF front-ends are forced to process signals with varying statistical characteristics. 

\rev{These two sources of uncertainty create a distinct waveform-design condition for AI-RAN: the waveform must interface with both model-dependent input statistics and deployment-dependent impairments, rather than a prescribed constellation and a fixed design objective. As a result, design intuitions established under conventional fixed-constellation assumptions may not directly transfer to AI-RAN settings.}
In conventional systems, DFT-spread orthogonal frequency-division multiplexing (DFT-S-OFDM) is often preferred over orthogonal frequency-division multiplexing (OFDM) for bounded constellations such as QAM. Its single-carrier-like structure preserves bounded amplitude behavior more directly in the time domain, leading to lower PAPR. AI-generated semantic symbols, however, can be unbounded and heavy-tailed (e.g., following a Student’s-$t$ distribution, which has heavier tails than a Gaussian)~\cite{yoo2025symbol}. In this regime, preserving the input statistics can become a liability: extreme symbol realizations can be carried directly into the transmit waveform, increasing the risk of PA saturation.

\rev{OFDM, by contrast, mixes symbols across subcarriers so that each time-domain sample reflects the aggregate contribution of many input symbols. For conventional bounded constellations such as QAM, this Gaussianizing effect is well known to increase PAPR. When rare extreme symbols dominate the peak behavior, as can occur for heavier-tailed-than-Gaussian inputs, the same mixing can reduce their dominance by distributing their influence across samples, reversing the conventional PAPR intuition. Fig.~\ref{fig:papr_ccdf} and \ref{fig:waveform_distributions} illustrate this behavior, showing that PAPR and signal statistics depend jointly on the input symbol statistics and the waveform structure.}

\rev{This leads to a distribution-dependent design guideline for PAPR. For bounded or lighter-tailed-than-Gaussian inputs, symbol-preserving mappings such as DFT-S-OFDM tend to retain favorable amplitude statistics and can achieve lower PAPR. In contrast, when the input distribution is sufficiently heavy-tailed such that rare extreme symbols dominate the peak behavior, stronger statistical mixing can distribute the influence of these extremes across multiple time-domain samples and can therefore become more favorable for PAPR.}
\rev{Table~\ref{tab:conventional_vs_ai} summarizes these differences between conventional signaling and the AI-native PHY. Taken together, these observations indicate that AI-RAN waveform design is fundamentally an interface problem because both transmitted-symbol statistics and decoder-input error statistics vary across models and deployments.}

We therefore argue that AI-RAN requires an explicit abstraction layer over both error and signal statistics to mediate the interaction between AI models and the physical layer. From this perspective, waveform abstraction should be judged by two design objectives:
\begin{itemize}
  \item \emph{AI-facing invariance}: the effective impairments seen by the AI model should become less deployment-specific and less structurally mismatched, so that the model can operate more robustly across diverse channel and hardware conditions without deployment-specific adaptation.
  \item \emph{RF-facing regularity}: the transmitted signal statistics for the RF front-end should become more standardized and predictable across AI models and tasks, so that the hardware can operate under practical constraints with reduced sensitivity to model-dependent symbol variability.
\end{itemize}

\rev{Together, these objectives define a stable statistical interface between the AI model and the physical layer. As illustrated in Fig.~\ref{fig:abstraction}, waveform abstraction follows the same principle as OS virtualization. An operating system hides hardware-specific complexity behind standardized interfaces, allowing applications to run without being redesigned for each underlying platform. Likewise, waveform processing can shield AI models from deployment-specific channel and RF variability while presenting the physical layer with more predictable signal statistics. In this sense, the waveform mediates between two heterogeneous sides of the system and provides a natural mechanism for realizing statistical abstraction at the AI-RF interface.}

\begin{table*}[t]
\centering
\caption{Conventional signaling assumptions versus the AI-native PHY motivating waveform abstraction.}
\label{tab:conventional_vs_ai}
\renewcommand{\arraystretch}{1.2}
\begin{tabular}{p{0.13\textwidth} p{0.22\textwidth} p{0.24\textwidth} p{0.31\textwidth}}
\hline
\textbf{Aspect} & \textbf{Conventional signaling} & \textbf{AI-native PHY} & \textbf{Implication for abstraction} \\
\hline
Transmitted symbol source
& Fixed constellations such as QAM
& Model- and task-dependent symbols from AI encoders
& The interface can no longer assume universal symbol statistics \\

Symbol amplitude statistics
& Bounded and tightly controlled
& Potentially unbounded, heavy-tailed, and data-dependent
& Preserving input statistics may become harmful \\

Channel/error assumption
& Simple models with relatively uniform residuals
& Structured, deployment-dependent residual impairments
& The interface should regularize effective errors seen by the AI model \\

Dominant design intuition
& Optimize modulation and equalization under fixed assumptions
& Manage the statistical interface between AI models and physical conditions
& Waveform design shifts from modulation choice to abstraction design \\

Hardware-facing requirement
& RF chains target standardized waveforms and bounded symbols
& RF front-ends must handle evolving, nonstandard signal statistics
& The waveform should present more predictable signal statistics to hardware \\

Application-facing requirement
& Receivers rely on explicit signal models
& AI models may be trained under simplified conditions such as AWGN
& The waveform should make effective impairments less structured and less deployment-specific \\
\hline
\end{tabular}
\end{table*}

\section{Waveform Design as an Abstraction Layer}

Having established the need for a statistical abstraction layer, we now examine how waveform design provides a concrete and practical realization of this interface in AI-RAN. Positioned at the boundary between the AI model and the physical layer, the waveform shapes both the transmitted samples presented to RF hardware and the effective impairments presented back to the AI model after propagation. This interface can be controlled without modifying the internal structure of either the AI model or the channel.

For waveform design to serve as an abstraction layer, a key consideration is how it shapes the statistical conditions seen on both sides of the AI-RF interface. In particular, we focus on the following two design principles:
\begin{itemize}
  \item \emph{Marginal-statistics regularization}: The waveform can reshape the marginal distributions of both transmitted signals and effective signal errors at the interface, making their behavior more predictable and less sensitive to the specific AI model or deployment condition.
  \item \emph{Structured-dependence regularization}: The waveform can suppress structured dependencies across symbols or features, so that localized or systematic distortions introduced by channels, hardware impairments, or model-specific symbol patterns do not remain coherently aligned with model-sensitive directions.
\end{itemize}

\subsection{\rev{Principle I: Marginal-Statistics Regularization}}

The first design principle is to regularize the marginal statistics, i.e., the distributions of individual signal or error samples considered one at a time, at the AI-RF interface into a more well-behaved and predictable form. One way to realize this principle is through statistical mixing. Through spreading-induced mixing, each output sample becomes a superposition of multiple symbol or impairment components. Under mild conditions, this aggregation can drive the marginal statistics toward a more Gaussian-like form through a central-limit-like averaging effect, reflecting the general intuition that mixing tends to smooth and stabilize statistics.

This regularization can be beneficial from both sides of the interface. From the AI model's viewpoint, regularizing decoder-input error statistics can reduce sensitivity to deployment-specific variations in noise, interference, or residual impairments such as CFO. From the RF hardware viewpoint, particularly when the input statistics exhibit heavy tails, regularizing the transmitted-signal statistics can reduce the dominance of extreme symbol values and lead to more predictable peak behavior and clipping, simplifying back-off design and improving power amplifier efficiency.

\rev{The appropriate degree of mixing, however, depends on the statistics being regularized. OFDM already provides a basic form of marginal-statistics regularization through one-dimensional Fourier mixing, which tends to Gaussianize the time-domain samples by aggregating many subcarrier components. By contrast, DFT-S-OFDM preserves a stronger single-carrier-like structure, so its time-domain behavior remains more directly tied to the input symbol statistics. As discussed earlier, this distinction becomes especially important when rare extreme input symbols dominate the peak statistics, as can occur for heavier-tailed-than-Gaussian semantic-symbol distributions. In this regime, preserving the input statistics more directly can retain these extreme amplitudes, whereas mixing can distribute their influence across multiple samples and regularize the marginal statistics toward a more Gaussian-like form. Conversely, for bounded or lighter-tailed inputs, preserving the original symbol statistics can be more favorable for peak behavior.}
\rev{Accordingly, the degree of marginal-statistics regularization can be quantified through distributional measures such as skewness, excess kurtosis, and the Kolmogorov distance to a Gaussian reference, together with RF-facing metrics such as PAPR and tail statistics.}


\subsection{\rev{Principle II: Structured-Dependence Regularization}}

\rev{The second design principle is to suppress structured dependencies that remain aligned with model-sensitive directions. AI models trained under an AWGN assumption are exposed primarily to independent, unstructured perturbations and therefore learn to operate under error patterns with little systematic dependence across neighboring symbols or features. In practical deployment, however, frequency-selective channels, imperfect equalization, and RF hardware impairments can introduce residual errors with structured dependencies across time, frequency, or feature dimensions. Such structured mismatch can degrade performance when residual dependencies become aligned with directions to which the model is particularly sensitive. As shown in our concurrent work~\cite{yoo2026train}, this interaction can be characterized through a local sensitivity map that identifies neighboring-symbol or feature couplings to which the trained model is particularly sensitive. Residual correlation concentrated along these sensitive directions can therefore cause disproportionate performance loss. Accordingly, waveform design should aim to disrupt structured dependencies where they interact most strongly with the model, without necessarily enforcing global independence.}

As one realization of this principle, waveform operations can reorder, randomize, and mix symbol components. Permutation, or interleaving, separates neighboring symbols in time or frequency, disrupting local correlation patterns that would otherwise remain aligned with the model's sensitive neighborhoods~\cite{yoo2025bridging}. Random phase dithering further weakens coherent structure before mixing by introducing randomized phase weights, so that the resulting linear combinations become less coherently aligned and the off-diagonal structure of the effective impairment covariance can be suppressed. Spreading then disperses the remaining correlated effects across a larger set of symbols while also averaging the diagonal error variance across components. Together, these operations provide one example of how waveform design can make residual distortions less locally structured, less unevenly concentrated, and less aligned with model-sensitive directions. Because these operations are norm-preserving and invertible, the abstraction layer does not itself inject additional noise or discard semantic information; instead, it reshapes the statistics of channel-induced errors presented to the AI model.
\rev{The practical effectiveness of structured-dependence regularization can be evaluated through end-to-end neural-network performance, which captures whether reducing structured mismatch translates into improved task performance.}

\begin{figure}[t]
  \centering
    \includegraphics[width=0.9\columnwidth]{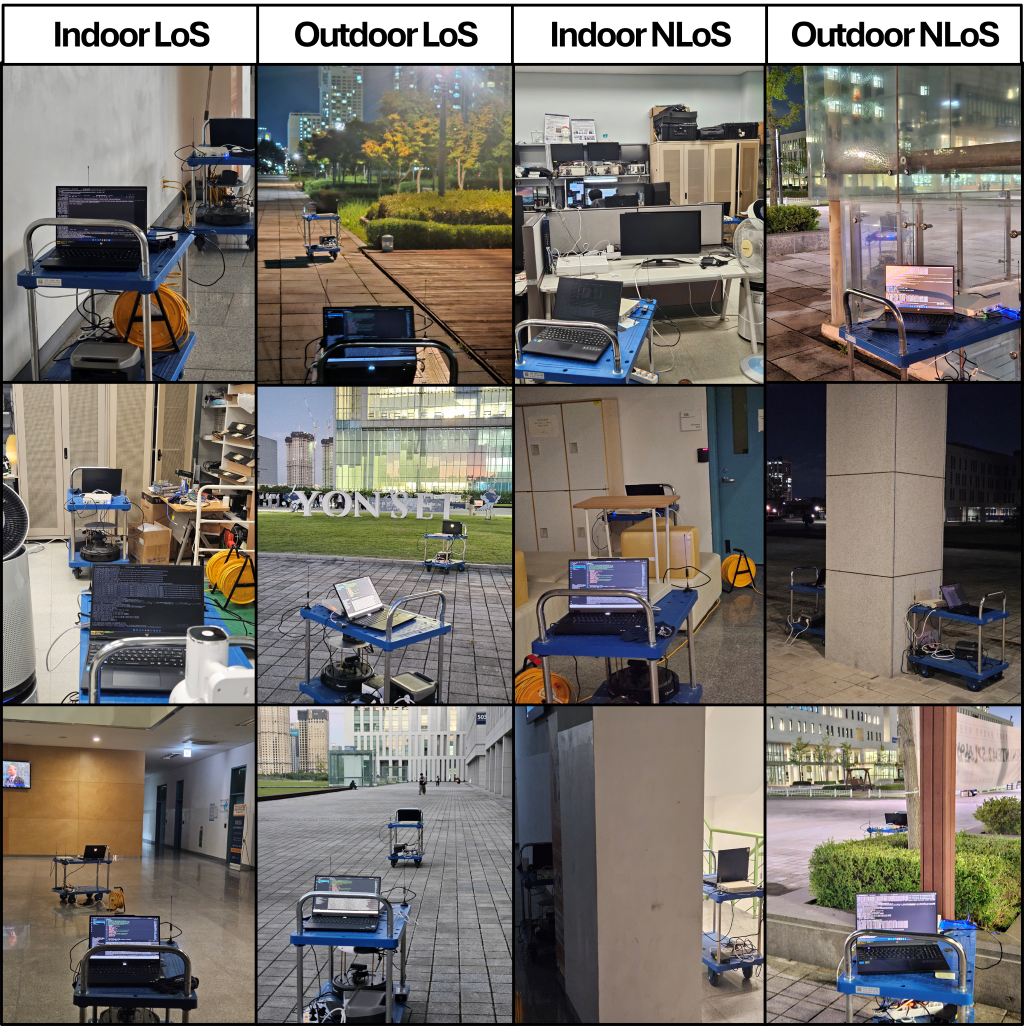}
    \caption{\rev{OTA test environments used for evaluation, covering indoor and outdoor LoS/NLoS conditions with three measurement locations per condition.}}
  \label{fig:testbed}
\end{figure}

\begin{figure*}[!t]
\centering
\subfloat[]{%
\includegraphics[width=0.46\textwidth]{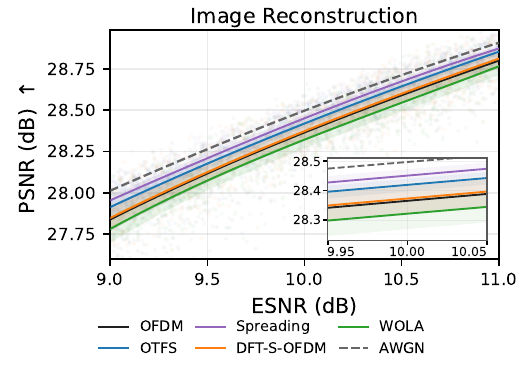}
\label{fig:psnr_usrp_curve}
}
\hfill
\subfloat[]{%
\includegraphics[width=0.46\textwidth]{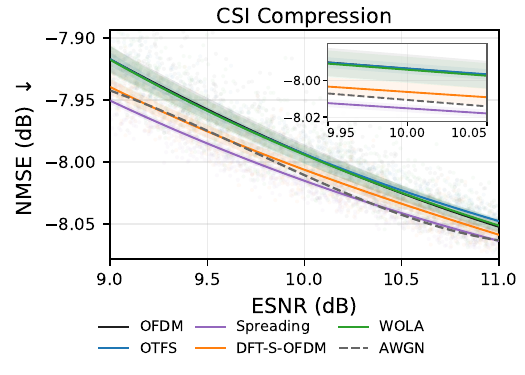}
\label{fig:nmse_csi_curve}
}
\caption{\rev{(a) Image-reconstruction PSNR (higher is better) and (b) CSI-reconstruction NMSE (lower is better) versus measured ESNR, aggregated across 12 wireless environments with 100 trials per waveform and task in each environment using an SDR-based prototype. Points denote transmission trials and solid curves denote third-order polynomial fits.}}
\label{fig:waveform_abstraction}
\end{figure*}

\section{Empirical Prototype Validation of the Abstraction Principle}

This section provides prototype-based empirical validation for the abstraction principle through OTA measurements and interface-level statistical analysis. We focus on how waveform choice can mitigate deployment-dependent error mismatch at the AI-facing side and how it reshapes the signal statistics presented to the RF front-end. \rev{As an illustrative example, we use the spreading-based waveform from our concurrent work~\cite{yoo2026train}. Detailed mathematical and component-wise analyses of the corresponding operations are provided in that work.}

\subsection{Experimental Setup}


\rev{The OTA experiments use Ettus USRP X310 software-defined radios at 2.2~GHz with a \(2\times2\) multiple-input multiple-output (MIMO) link, two spatial streams, 72 occupied subcarriers, a 128-point fast Fourier transform (FFT), 15~kHz subcarrier spacing, and zero-forcing (ZF) equalization. We compare conventional OFDM, DFT-S-OFDM, transmitter-side windowed overlap-and-add (TX-WOLA) OFDM, an OTFS-like two-dimensional spreading baseline, and the spreading waveform from our concurrent work~\cite{yoo2026train}, which combines the two-dimensional spreading transform with permutation and phase dithering.
To evaluate robustness to deployment conditions, we conduct OTA measurements at 12 distinct locations spanning indoor/outdoor and line-of-sight (LoS)/non-line-of-sight (NLoS) conditions, with three locations for each of the four propagation categories. The NLoS locations include diverse blockage conditions such as glass partitions, concrete walls, partial blockage, and outdoor vegetation. For each task, waveform, and environment, we collect 100 transmission trials, resulting in 1,200 OTA trials per waveform and task. Fig.~\ref{fig:testbed} shows the evaluated environments.}

\rev{For image reconstruction, we use a CNN-based semantic communication model trained on ImageNet over a 10~dB AWGN channel, which maps each \(256\times256\) image to 16,384 complex symbols. Reconstruction quality is measured by peak signal-to-noise ratio (PSNR) in dB, defined from the image-domain mean-squared error (MSE) with the normalized image peak fixed at one, with higher values indicating better performance. For CSI feedback, we adopt AnalogDeepCMC~\cite{mashhadi2020analog}, a fully convolutional autoencoder for continuous CSI feedback. We use the DeepMIMO i3 dataset~\cite{alkhateeb2019deepmimo}, with each \(256\times32\) complex CSI sample compressed into 32 complex feedback symbols. The model is trained on 100,000 samples over a fixed 10~dB AWGN channel using an MSE objective and then frozen for all waveform and OTA evaluations. CSI reconstruction quality is measured by normalized mean squared error (NMSE) in dB, defined as the reconstruction-error power normalized by the original CSI power, with lower values indicating better performance. For both tasks, we report effective signal-to-noise ratio (ESNR), defined as the ratio of the original AI-generated symbol power to the residual error power at the corresponding AI-decoder input after equalization and inverse waveform processing.}

\subsection{Results}

\rev{Fig.~\ref{fig:waveform_abstraction} summarizes the application-level OTA results from the perspective of statistical abstraction. Fig.~\ref{fig:psnr_usrp_curve} reports semantic image-reconstruction PSNR, while Fig.~\ref{fig:nmse_csi_curve} reports CSI-reconstruction NMSE, with the results aggregated across 12 indoor/outdoor and LoS/NLoS measurement environments. Across both AI-RAN tasks and the measured ESNR range, the proposed spreading-based waveform consistently outperforms conventional OFDM without waveform-specific retraining. More importantly, it also provides better task performance than DFT-S-OFDM and the OTFS-like two-dimensional spreading baseline, indicating that statistical spreading alone does not account for the full gain. Rather, the results are consistent with the benefit of augmenting spreading with permutation and random phase dithering to address structured dependence in accordance with the proposed design principles. TX-WOLA-OFDM, by contrast, closely tracks conventional OFDM, suggesting that transmitter-side windowing alone has limited impact on the training--deployment mismatch in these experiments. Overall, the consistent behavior across two distinct AI-RAN tasks and diverse OTA environments supports waveform-level statistical regularization as a mechanism for improving deployment robustness beyond a single model, task, or propagation setting.}

\rev{Numerical results further show that our spreading waveform produces a substantially more Gaussian-like decoder-input error marginal. For each channel realization, the error samples are independently centered and scaled to zero mean and unit variance and then pooled for evaluation. The resulting Kolmogorov distance, skewness, and excess kurtosis are $0.0011$, $0.0011$, and $-0.014$ under spreading, compared with $0.0273$, $0.0102$, and $3.61$ for DFT-S-OFDM and $0.0955$, $-1.34$, and $264.67$ for OFDM, respectively. These results support the view that waveform design can act as an error-statistics abstraction layer between the physical channel and the AI model.}

\rev{From the hardware-facing perspective, Fig.~\ref{fig:waveform_distributions} shows that the proposed spreading waveform also provides effective marginal-statistics regularization for the time-domain samples presented to the RF front-end. For the real-valued time-domain samples, the spreading waveform yields a Kolmogorov distance, skewness, and excess kurtosis of $0.0008$, $0.0012$, and $0.018$, respectively, compared with $0.0415$, $-0.0389$, and $2.93$ for DFT-S-OFDM and $0.0125$, $-0.0074$, and $0.685$ for OFDM. Thus, the spreading operation produces a markedly more Gaussian-like time-domain marginal. This behavior is consistent with its stronger averaging across symbol components, which suppresses the heavy-tailed structure inherited from the semantic symbols and presents the RF front-end with a more regular statistical input.}

\rev{The PAPR behavior in Fig.~\ref{fig:papr_ccdf} is consistent with this statistical regularization. For the heavy-tailed ImageNet semantic symbols, the spreading waveform shifts the PAPR complementary cumulative distribution function (CCDF), which captures the probability that the PAPR exceeds a given value, noticeably to the left. This reduces the occurrence of rare high-amplitude time-domain samples and improves PAPR by roughly 6~dB relative to DFT-S-OFDM at a fixed low-CCDF point. Taken together with the distributional diagnostics above, these results support the RF-facing role of waveform abstraction: the waveform can transform irregular semantic-symbol statistics into a more predictable hardware-facing distribution, thereby providing a more standardized statistical interface across symbol sources.}


\section{\rev{System-Level Implications and Future Research Directions}}
\rev{The discussion so far suggests a broader waveform-design perspective for AI-native systems: when both input-symbol statistics and deployment errors are variable, waveform processing can be used to regularize the statistical interface. This interface-level role helps decouple the AI model, RF hardware, and physical channel, reducing the need for model-specific RF design and deployment-specific retraining and leading to several system-level implications.}

One implication is reduced deployment-specific retuning.
\rev{In the OTA experiments, the spreading waveform improves the performance of two fixed AWGN-trained AI models, a semantic image-reconstruction codec and a CSI-feedback model, across 12 distinct indoor/outdoor and LoS/NLoS measurement environments without waveform-specific retraining.
This suggests that waveform-level abstraction can absorb part of the deployment-dependent channel and residual-impairment variability without modifying the model itself, which can reduce operational overhead in practical deployments.}

A second implication is RF-side regularization. For the heavy-tailed ImageNet symbols considered here, the spreading waveform improves PAPR by roughly 6~dB relative to DFT-S-OFDM at a fixed low-CCDF point. More predictable peak statistics can relax digital back-off requirements and improve power amplifier efficiency without constraining the internal structure or output distribution of the AI model.

Because the abstraction acts at the interface rather than inside the model, it also helps decouple RF front-end design from the rapid evolution of AI models. As architectures, objectives, and symbol representations change, the RF chain can remain more stable provided that the abstraction layer continues to enforce compatible signal statistics. More broadly, this perspective shifts the design emphasis away from explicit constellation shaping or model-specific tuning. In AI-RAN, the exact geometry of the transmitted symbols becomes less critical than how their statistics are regularized and presented at the interface. In this sense, a standardized statistical interface can support a more portable AI-RAN stack and a path toward ``train-once, deploy-broadly'' operation.

\rev{These findings also suggest several directions for future research. First, the degree of statistical prior incorporated into the abstraction layer provides a way to balance universality and communication quality. While the fixed waveform considered here prioritizes model- and environment-agnostic operation, statistically informed designs could exploit coarse ensemble statistics across representative channel environments or AI-model families without requiring per-deployment adaptation. Second, extending the abstraction principle across broader AI tasks, model architectures, and channel environments can help identify statistical properties that remain useful for interface-level design beyond the specific settings considered here. Finally, developing common benchmarking criteria could provide a quantitative basis for comparing waveform abstraction strategies and, ultimately, for defining statistical interfaces in future AI-native air interfaces.}


\section{Concluding Remarks}
This article examined waveform design in AI-native wireless systems as an interface problem between the AI model and the physical medium. We argued that waveform design should be viewed not merely as a modulation choice, but as a statistical abstraction layer. Examples based on spreading, permutation, and phase dithering illustrated how waveform structure can reshape interface statistics, mitigate structured mismatch, and improve deployment robustness. We further showed that waveform behavior in AI-RAN can depart significantly from conventional intuition developed for fixed conventional constellations, motivating a shift in design emphasis from modulation optimality to abstraction quality.
\rev{OTA experiments across semantic image reconstruction and CSI feedback in 12 indoor/outdoor and LoS/NLoS environments further demonstrated that the same waveform-processing principle improves the deployment robustness of distinct fixed AWGN-trained AI models.}
Overall, this perspective suggests that robust AI-RAN deployment benefits from a sufficiently stable statistical interface through which diverse AI models and diverse physical environments can interoperate.

\bibliographystyle{IEEEtran}
\bibliography{ref}

\begin{IEEEbiography}
[{\includegraphics[width=1in,height=1.25in,clip,keepaspectratio]{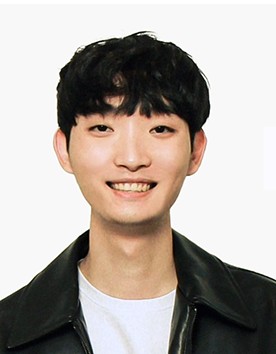}}]{Hanju Yoo} (Member, IEEE) received the B.S. degree (summa cum laude) and Ph.D. degree from the School of Integrated Technology, Yonsei University, South Korea, in 2021 and 2026, respectively. He is currently a Postdoctoral Researcher with the Computing Research Institute, Yonsei University. His research interests include semantic communications, wireless system prototyping, and wireless digital twins.
\end{IEEEbiography}

\begin{IEEEbiography}
[{\includegraphics[width=1in,height=1.25in,clip,keepaspectratio]{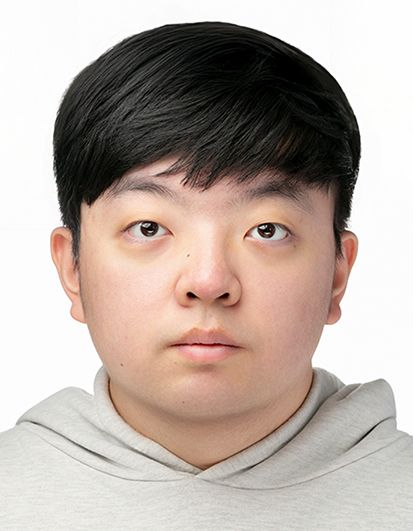}}]{Minjae Ko} (Graduate Student Member, IEEE) received the B.S. and M.S. degrees from the School of Integrated Technology, Yonsei University, South Korea, in 2021 and 2024, respectively. He is currently pursuing the Ph.D. degree with the School of Integrated Technology, Yonsei University. His research interests include wireless communications, waveform design, integrated sensing and communications, and wireless digital twins.
\end{IEEEbiography}

\begin{IEEEbiography}
[{\includegraphics[width=1in,height=1.25in,clip,keepaspectratio]{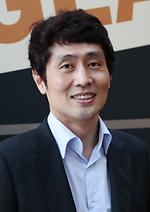}}]{Songkuk Kim} (Member, IEEE) received the Ph.D. degree in computer science from the University of Michigan, Ann Arbor, MI, USA, in 2005. From 2005 to 2007, he was a Research Staff with Xerox Research Center, and was with Google as a Software Engineer, until 2011. He is currently an Assistant Professor with the School of Integrated Technology, Yonsei University, South Korea. His research interests include machine learning, big data mining, and cloud computing.
\end{IEEEbiography}

\begin{IEEEbiography}[{\includegraphics[width=1in,height=1.25in,clip,keepaspectratio]{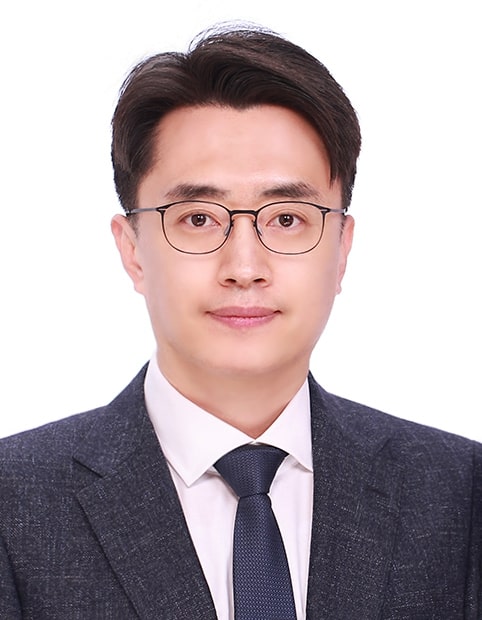}}]{Chan-Byoung Chae} (Fellow, IEEE) received the Ph.D.~degree in electrical and computer engineering from The University of Texas at Austin, Austin, TX, USA, in 2008. From 2001 to 2005, he was a Research Engineer at the Telecommunications R\&D Center, Samsung Electronics, Suwon, South Korea. He was a Postdoctoral Research Fellow at Harvard University, Cambridge, MA, USA, from 2008 to 2009, and a Member of Technical Staff at Bell Labs, Alcatel-Lucent, Murray Hill, NJ, USA, from 2009 to 2011. He is currently an Underwood Distinguished Professor and Lee Youn Jae Fellow in the School of Integrated Technology at Yonsei University, South Korea.
		
Dr.~Chae's honors include the 2026 IEEE ComSoc Heinrich Hertz Award, the 2025 IEEE ComSoc Education Award, the 2026 IEEE ICC Best Paper Award, the \textit{IEEE/KICS Journal of Communications and Networks} Best Paper Award (2018 and 2026), the Ministry of Science and ICT Award (2024), the Ministry of Education Award (2024), the KICS Haedong Scholar Award (2023), and the two CES Innovation Awards (2023). His other honors include Best Demo Awards at IEEE ICC (2022), IEEE WCNC (2020), IEEE DySPAN (2018), and IEEE INFOCOM (2015), the NAEK Best Young Engineer Award (2019), the IEIE/IEEE Joint Award for Young IT Engineer of the Year (2014), the \textit{IEEE Signal Processing Magazine} Best Paper Award (2013), the IEEE ComSoc Asia-Pacific Outstanding Young Researcher Award (2012), and the IEEE VTS Daniel E.~Noble Fellowship Award (2008).
		
Dr.~Chae has held several editorial positions, including Editor-in-Chief of the \textsc{IEEE Transactions on Molecular, Biological, and Multi-Scale Communications}, Senior Editor of the \textsc{IEEE Wireless Communications Letters}, and Editor for the \textit{IEEE Communications Magazine}, \textsc{IEEE Transactions on Wireless Communications}, and \textsc{IEEE Journal on Selected Areas in Communications}. He was an IEEE ComSoc Distinguished Lecturer from 2020 to 2023 and was an IEEE VTS Distinguished Lecturer from 2024 to 2025. He is an IEEE Fellow and elected member of the National Academy of Engineering of Korea and the National Academy of Inventors, USA.
\end{IEEEbiography}

\begin{IEEEbiography}
[{\includegraphics[width=1in,height=1.25in,clip,keepaspectratio]{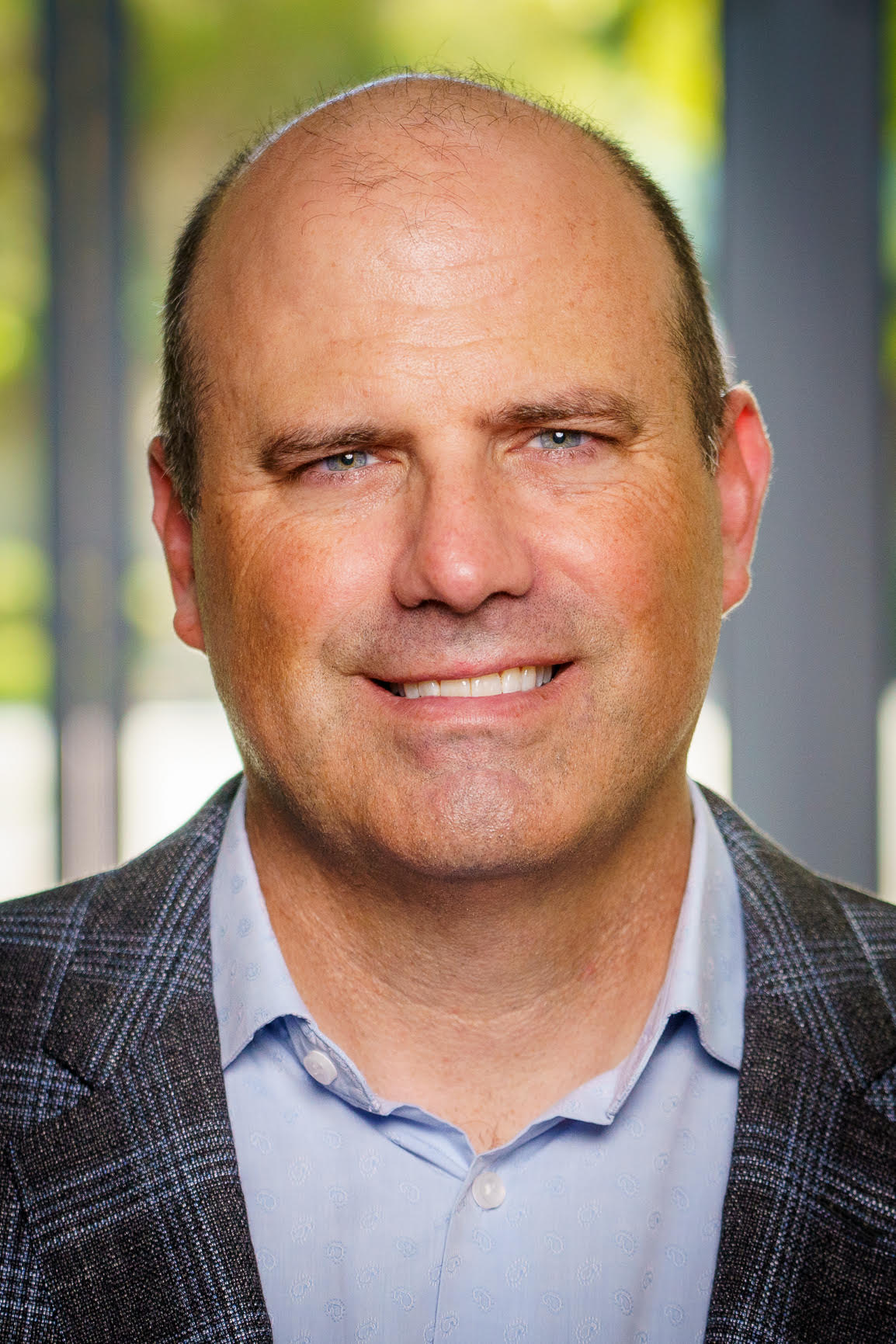}}]{Robert W. Heath Jr.} (Fellow, IEEE) is the Charles Lee Powell Chair in Wireless Communications in the Department of Electrical and Computer Engineering at the University of California, San Diego. He is also President and CEO of MIMO Wireless Inc. From 2020 to 2023 he was the Lampe Distinguished Professor at North Carolina State University and co-founder of 6GNC. From 2002 to 2020 he was with The University of Texas at Austin, most recently as Cockrell Family Regents Chair in Engineering and Director of UT SAVES. He received the B.S.\ and M.S.\ degrees in electrical engineering from the University of Virginia in 1996 and 1997, and the Ph.D.\ in electrical engineering from Stanford University in 2002. He authored ``Introduction to Wireless Digital Communication'' (Prentice Hall, 2017) and ``Digital Wireless Communication: Physical Layer Exploration Lab Using the NI USRP'' (National Technology and Science Press, 2012), and co-authored ``Millimeter Wave Wireless Communications'' (Prentice Hall, 2014) and ``Foundations of MIMO Communication'' (Cambridge University Press, 2018).

Dr.\ Heath has co-authored award-winning conference and journal papers, including the 2017 Marconi Prize Paper Award, the 2019 IEEE Communications Society Stephen O.\ Rice Prize, the 2020 IEEE Signal Processing Society Donald G.\ Fink Overview Paper Award, the 2021 IEEE Vehicular Technology Society Neal Shepherd Memorial Best Propagation Paper Award, the 2022 IEEE Vehicular Technology Society Best Vehicular Electronics Paper Award, and the 2024 IEEE Signal Processing Society Donald G.\ Fink Overview Paper Award. Other recognitions include the 2017 EURASIP Technical Achievement Award, the 2019 IEEE Kiyo Tomiyasu Award, the 2021 IEEE Vehicular Technology Society James Evans Avant Garde Award, and the 2025 IEEE/RSE James Clerk Maxwell Medal. He was elected to the National Academy of Engineering in 2025, a Fellow of the American Association for the Advancement of Science in 2024, a Fellow of the National Academy of Inventors in 2017, and a Fellow of the IEEE in 2011. He was Editor-in-Chief of IEEE Signal Processing Magazine from 2018 to 2020, a member-at-large of the IEEE Communications Society Board of Governors (2020--2022), and a member-at-large of the IEEE Signal Processing Society Board of Governors (2016--2018). He is a licensed Amateur Radio Operator, a Private Pilot, and a registered Professional Engineer in Texas.
\end{IEEEbiography}

\vfill

\end{document}